\documentclass[aip,pof,reprint,amsmath,amssymb,longbibliography]{revtex4-2}\usepackage{graphicx}

\usepackage{xcolor}
\usepackage{dcolumn}
\usepackage{CJKutf8}
\usepackage{bm}
\usepackage[T1]{fontenc}
\usepackage{microtype}

\usepackage{textcomp}
\usepackage{hyperref}

\begin{document}
\title{Dynamics of Bubble Coalescence under Asymmetric Boundary Constraints by Wall and Capillary}
\author{Jiahua Li}
\affiliation{State Key Laboratory of Engines, Tianjin University, Tianjin, 300350, China.}%
\author{Tao Wang}
\affiliation{State Key Laboratory of Engines, Tianjin University, Tianjin, 300350, China.}%
\author{Mengqi Ye}
\affiliation{State Key Laboratory of Engines, Tianjin University, Tianjin, 300350, China.}%
\author{Hanli Bi}
\email{Corresponding author: bhlbhl12345@126.com}
\affiliation{National Key Laboratory of Spacecraft Thermal Control, Beijing Institute of Spacecraft System Engineering, Beijing 100094, China.}%
\author{Tianyou Wang}
\affiliation{State Key Laboratory of Engines, Tianjin University, Tianjin, 300350, China.}%
 \affiliation{National Industry-Education Platform of Energy Storage, Tianjin University, Tianjin, 300350, China.}
\author{Zhizhao Che}
\email{Corresponding author: chezhizhao@tju.edu.cn}
 \affiliation{State Key Laboratory of Engines, Tianjin University, Tianjin, 300350, China.}
 \affiliation{National Industry-Education Platform of Energy Storage, Tianjin University, Tianjin, 300350, China.}

\begin{abstract}
Bubble coalescence near a wall is common in boiling, water electrolysis, and gas--liquid reaction processes, where wall confinement, wettability, and three-phase contact-line motion strongly affect the dynamics. Previous studies have mainly considered two bubbles attached to the same solid surface, leaving asymmetric wall constraints unexplored. Here, we employ an experimental configuration in which a wall-attached bubble coalesces with a capillary-held bubble. This configuration retains the geometrical constraint and contact-line effects imposed by the wall while allowing the initial contact orientation of the two bubbles relative to the wall to be controlled accurately. The coalescence process is divided into three stages: bridge growth, large-amplitude oscillation accompanied by contact-line displacement, and stable damped oscillation. Early bridge growth follows the inertial--capillary 1/2-power law. After bridge development, capillary waves reach the wall and drive contact-line motion, with the net contact-diameter change generally increasing as the contact latitude and gas-side contact angle decrease. Under some conditions, the coalesced bubble exhibits composite oscillations characterized by repeated local amplitude growth and decay, associated with asymmetric and temporally offset interfacial motions on the two sides. These results clarify how asymmetric wall constraints affect post-coalescence dynamics.
\end{abstract}

\maketitle

\section{Introduction}\label{introduction}
Bubble coalescence is a common two-phase-flow process in nature and is encountered in many applications, such as boiling heat transfer, water-splitting systems \cite{Selli2007,Muhich2016}, microbial electrolysis cells \cite{Logan2010,Ditzig2007,Logan2008}, gas--liquid reaction and synthesis processes \cite{Kaur2007,Dittmeyer2004}, froth flotation, and many other energy and chemical-engineering devices \cite{Xie2026,Liu2026Cavitation}. Coalescence between neighboring bubbles changes the bubble number, size distribution, and gas--liquid interfacial area. It consequently affects bubble residence, migration, and departure, with important implications for gas--liquid mass transfer, interfacial reactions, and system stability. In nucleate boiling, for example, the coalescence of bubbles generated at adjacent nucleation sites can alter the bubble departure frequency, local heat-flux fluctuations, and overall heat-transfer characteristics \cite{Coulibaly2019,Sadaghiani2020}. During water electrolysis, bubbles covering an electrode impede reactant transport and increase local ohmic and mass-transfer resistances \cite{Vogt2005,Bashkatov2024,Zhang2024,Xie2026}. Coalescence can promote bubble growth and earlier departure, but the larger coalesced bubble may also cover a greater active area before it departs. In gas--liquid reactors and flotation systems, bubble coalescence reduces the gas--liquid interfacial area per unit volume and alters bubble slip velocity, residence time, and particle collection. A detailed understanding of interfacial evolution, energy conversion, and the controlling mechanisms of bubble coalescence is therefore important for manipulating bubble behavior, optimizing gas--liquid equipment, and improving mass-transfer and energy-conversion efficiencies.

Bubble coalescence generally comprises bubble approach, thinning and rupture of the intervening liquid film, bridge formation and growth, and post-coalescence oscillation. As two bubbles approach one another, a thin liquid film forms in the contact region. Capillary and hydrodynamic forces drain the film until it reaches a critical thickness and ruptures \cite{Li1996,Yaminsky2010,Rice2006,Munro2015}. The rupture creates a highly curved gas bridge between the bubbles, and the resulting local Laplace-pressure difference drives rapid bridge expansion. Using high-speed imaging, Paulsen et al.~\cite{Paulsen2014} showed that bubble coalescence in a low-viscosity outer liquid differs geometrically from droplet coalescence at early times and that the bridge scale can follow an inertial--capillary $t^{1/2}$ growth law. Munro et al.~\cite{Munro2015} subsequently described bubble coalescence as the radial expansion of a hole in the thin liquid sheet between two bubbles. Their similarity theory incorporated the Ohnesorge number and showed that liquid viscosity primarily changes the prefactor of the growth law while leaving the early-time exponent of 1/2 unchanged. Numerical work by Anthony et al.~\cite{Anthony2017} further verified this early-time scaling and revealed the transition from locally singular bridge growth to global shape reconfiguration. Inertial--capillary bridge scaling has thus become a basic framework for describing the early dynamics of bubble coalescence.

In addition to fluid properties, unequal parent-bubble sizes introduce geometrical asymmetry. Kim et al.~\cite{Kim2015} and Weon and Je \cite{Weon2012} identified relationships between coalescence preference/location and the size inequality of the two bubbles, and Chen et al.~\cite{Chen2017} further examined the effect of size ratio on the overall coalescence time. For substrate-bound microbubbles, Zhou et al.~\cite{Zhou2018} used synchrotron high-speed imaging and numerical simulation to study the early coalescence of unequal bubbles. They found that bridge growth could still be described by a 1/2-power law and observed interfacial waves propagating away from the bridge region toward both bubbles. These results, together with observations that bubble pinch-off can retain inertia-dominated local dynamics under different contact-line conditions \cite{Ling2025}, suggest that local bridge growth may be relatively robust to far-field geometrical constraints. Whether a wall further modifies early bridge evolution through the contact orientation, attached-bubble geometry, and wettability, however, has not been examined systematically in experiments.

Rapid growth of the gas bridge during coalescence connects the two bubbles, reduces their total interfacial area, and releases surface energy. Part of this energy is converted into kinetic energy of the moving interface and surrounding liquid and propagates along the newly formed bubble as capillary waves, producing large deformations followed by decaying oscillations. Stover et al.~\cite{Stover1997} experimentally observed that the surface energy released by coalescence drives large deformation of the merged bubble, followed by progressively damped oscillation. Saavedra Moreno et al.~\cite{SaavedraMoreno2017} used high-speed imaging and flow analysis to reveal the intense interfacial motion during the first oscillation cycle after film rupture. Moreno Soto et al.~\cite{MorenoSoto2018} studied slowly growing microbubbles at fixed nucleation sites and divided coalescence into bridge formation, capillary-wave propagation along the bubble surface, and departure of the coalesced bubble from the substrate. They showed that inertia and capillarity dominate the early process, whereas viscosity preferentially damps the higher-order modes in the capillary-wave packet.

The bubble deformation caused by coalescence affects the viscous dissipation of the surrounding liquid field. Cattani and Forooghi \cite{Cattani2026} investigated bubble coalescence on solid substrates using direct numerical simulations. They found that the total viscous dissipation rate peaks near the instant when the merged bubble assumes a lemon-like shape, after which the propagation of surface deformation slows. The dissipation is spatially concentrated, with particularly high local values near the bubble apexes at this stage. Their results provide a detailed numerical perspective on the relationship between interfacial deformation and dissipation during substrate-associated bubble coalescence.

In addition to shape oscillations, coalescence can excite volume oscillations and associated acoustic emission. Duineveld reported \cite{Duineveld1998} both volume and shape oscillations following the coalescence of rising bubble pairs. Volume oscillations involve compression and expansion of the gas, whereas capillary-driven shape oscillations primarily involve deformation of the interface. For an isolated bubble, the characteristic volume-oscillation frequency is commonly described by the Minnaert frequency.

The post-coalescence oscillatory response is governed by competition among inertia, capillary restoring forces, and viscous dissipation. Lattice-Boltzmann simulations by Chen et al.~\cite{Chen2019} showed that the Ohnesorge number can distinguish markedly damped oscillatory states from non-oscillatory coalescence states; under their conditions, a low Ohnesorge number produced pronounced underdamped oscillations, whereas increasing viscosity ultimately suppressed interfacial overshoot. Lu et al.~\cite{Lu2019} found that surfactants can alter the mobility of the gas--liquid interface and the drainage of the intervening liquid film, thereby affecting bubble coalescence. For dissolving bubbles, surfactants can also significantly modify the coalescence dynamics \cite{Hosen2022}. With regard to post-coalescence oscillations, Bournival et al.~\cite{Bournival2014} used high-speed imaging to directly investigate the coalescence and post-rupture oscillations of capillary-attached bubbles in nonionic surfactant solutions. Their results showed that the oscillation damping is jointly governed by interfacial elasticity and surfactant diffusion: a minimum level of interfacial elasticity is required to enhance damping, whereas faster surfactant diffusion weakens this dynamic response.

Overall, previous studies have established a basic picture including bridge growth, capillary-wave propagation, and damped oscillation. This picture, however, has been developed mainly for systems without a mobile three-phase contact line or with weak wall constraints. When a bubble is attached to a solid wall, the wall changes the initial bubble geometry and introduces a three-phase contact line, contact-angle hysteresis, and adhesion energy, making the post-coalescence energy partition fundamentally different from that of free bubbles. Lv et al.~\cite{Lv2021} found that the surface energy released when two surface bubbles coalesce can propel the merged bubble away from the wall at a size far below the buoyancy-controlled departure scale. They also used an energy balance to determine how parent-bubble size ratio limits jumping. Iwata et al.~\cite{Iwata2022} further studied the dynamics by which a coalesced bubble departs from a wall and emphasized the roles of capillary waves generated by bridge expansion and the subsequent shape recoil. Zhao et al.~\cite{Zhao2022} showed that a static contact angle alone is insufficient to predict whether a coalesced bubble will depart: the advancing and receding dynamic contact angles jointly govern contact-line motion and delineate departure and adhesion regimes.

Unlike freely suspended bubbles, wall-attached bubbles are governed by the coupled effects of contact geometry, wettability, and adhesion energy. Zhang et al.~\cite{Zhang2024} varied the spacing between two nucleation sites on a photoelectrochemical water-splitting electrode. They observed buoyancy-dominated, transitional, and coalescence-dominated periodic departure modes and demonstrated that nucleation-site arrangement affects reaction current by changing the departure radius and frequency. Wang et al.~\cite{Wang2025} defined the coalescence angle as the angle between the line joining the bubble centroids and the horizontal direction. Their dynamic observations and simulations showed that the relative contact orientation is an important geometrical parameter controlling post-coalescence motion and departure of wall bubbles. Through visualization beneath a transparent electrode and direct numerical simulation, Demirk{\i}r et al.~\cite{Demirkir2025} found that the coalescence bridge generally does not contact the wall directly. Instead, capillary waves generated by bridge expansion return to the contact region and trigger contact-line motion; competition among released surface energy, wall-adhesion energy, and viscous dissipation ultimately determines whether the bubble jumps or remains attached. They further proposed a global energy balance applicable across parent-bubble size ratios and liquid viscosities and showed that, at low effective Ohnesorge numbers, departure is favored when the dimensionless adhesion energy is sufficiently small relative to the released surface energy. Huang and Li \cite{Huang2026} used two-phase particle image velocimetry to study bubble formation, departure, and induced liquid flow on surfaces of different wettability. They found that wettability changes bubble size, departure frequency, the surrounding liquid motion, and coalescence between neighboring bubbles. These studies demonstrate that wall-bubble coalescence is not simply a geometrical variant of free-bubble coalescence, but a coupled process involving bridge growth, capillary-wave propagation, contact-line pinning and displacement, changes in adhesion energy, and viscous dissipation.

Although wall-bubble coalescence and the resulting departure have received considerable attention, most previous work has considered two bubbles attached to the same wall and has focused mainly on whether the merged bubble jumps from the surface. In many practical configurations, by contrast, only one side of the coalescing system is directly constrained by a wall. We therefore employ a configuration in which a wall-attached bubble coalesces with a capillary-held bubble. This arrangement retains the geometrical constraint and contact-line effects imposed by the wall while allowing the initial contact orientation relative to the wall to be controlled accurately. It thereby permits investigation of the interfacial propagation paths on the two sides, the evolution of capillary waves, and the effects of an asymmetric wall constraint. High-speed imaging is used here to record the coalescence of a wall-attached bubble and a capillary-held bubble. By varying the latitude of the relative contact position and the wall wettability, we systematically characterize the complete dynamics from bridge formation to final stabilization of the merged bubble. First, we measure bridge radius as a function of time to test whether inertial--capillary 1/2 scaling persists under wall confinement and changes in contact orientation. We then examine three-phase contact-line displacement during the initial large-amplitude oscillation and determine how contact position and wall wettability affect contact diameter, attachment area, and the inferred possible additional dissipation. Finally, we analyze global bubble deformation and centroid migration to distinguish the propagation behavior of capillary waves on the two sides and their influence on the late-stage oscillatory mode. The aim is to connect early bridge growth, contact-line motion, and subsequent interfacial oscillation and thereby provide a physical basis for controlling bubbles in boiling, water electrolysis, gas--liquid reactions, and other wall-bounded gas-evolving processes. In practical industrial systems such as water electrolysis systems and boiling surfaces, gas evolution occurs on highly structured or porous substrates. Consequently, neighboring bubbles rarely grow under identical symmetric constraints. A typical scenario involves the interaction between a bubble nucleated directly on the solid wall and a neighboring bubble extruding from a micropore or capillary tube within a porous transport layer. This asymmetric wall-capillary configuration represents the fundamental building block of such multi-bubble interactions in confined porous media, which has not been systematically addressed in previous studies focusing solely on symmetric wall-attached or two capillary-held pairs.

\section{Experimental methods}\label{experimental-methods}

\begin{figure}[htbp]
\centering
\includegraphics[width=\linewidth]{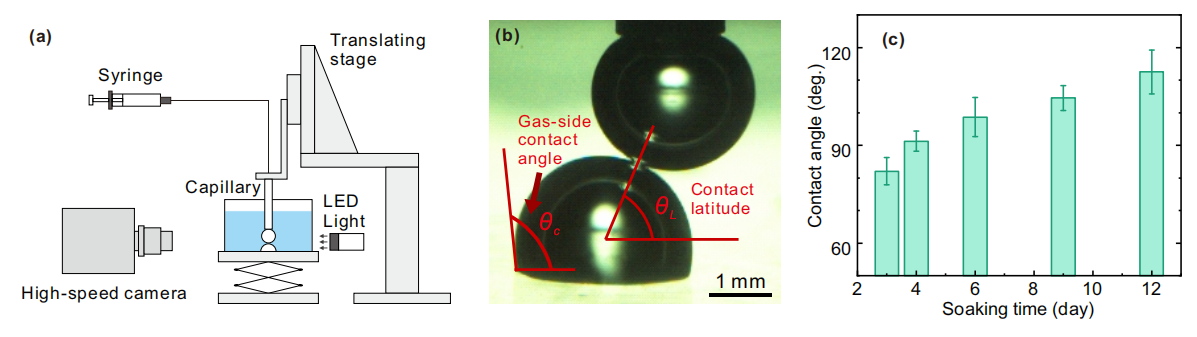}
\caption{(a) Schematic of the experimental apparatus; (b) definition of the contact latitude $\theta_L$ and gas-side contact angle $\theta_C$; and (c) gas-side contact angle $\theta_C$ of the wall as a function of immersion time. The error bars in Fig.~\ref{fig:figure01}(c) represent the standard deviation of the contact angle measurement.}\label{fig:figure01}
\end{figure}

The experimental apparatus is shown in Fig.~\ref{fig:figure01}(a). Experiments were conducted in an acrylic vessel measuring 100 mm $\times$ 100 mm $\times$ 70 mm. These dimensions of the vessel were much larger than the characteristic bubble size, thereby reducing the influence of the vessel sidewalls on bubble coalescence. Deionized water and air were used as the liquid and gas phases, respectively. At 20~$^\circ$C, the density of deionized water was 998 $\mathrm{kg}/\mathrm{m}^3$, viscosity was 1.002~$\mathrm{mPa}\cdot\mathrm{s}$, and surface tension was 71.4 mN/m. A syringe was driven by a microsyringe pump (LongerPump LSP02-1B), and bubbles were generated through capillaries. To produce the wall-attached bubble, a bubble of fixed volume was first generated at a capillary outlet. A multiaxis translation stage was then used to lower the capillary slowly until the bubble contacted the wall. Because the wall had been treated with a hydrophobic coating, the bubble spread spontaneously after contact. Once its spreading diameter had stabilized, the capillary was moved horizontally until the bubble detached from the capillary and remained attached to the wall. The second bubble was generated at the outlet of a vertically downward-facing capillary to minimize buoyancy-induced shape asymmetry. The diameters of both parent bubbles were maintained at approximately 2 $\pm$ 0.4 mm. The bubble was considered as a sphere for calculation, with a volume of about 4.2 mm$^3$. For the bubble held by capillary, the diameter definition was the same as that of a sphere. For the bubble attached to the wall, the contact angle was changed during the experiment, when the gas-side contact angle was less than $90^\circ$, the bubble was smaller than a hemisphere. Therefore, the diameter was defined as the diameter of the contact part between the bubble and the wall. When the gas-side contact angle was greater than $90^\circ$, the bubble was larger than a hemisphere, and the definition of diameter was the same as that of a sphere. The capillary was made of stainless steel. The outer diameter of the capillary was 1.64 mm, and the inner diameter was 1.2 mm. Because the contact latitude needed to be adjusted, the position of the capillary was not fixed, but its angle was always vertically downward. Gas was supplied using a syringe pump at a constant flow rate of 60~$\mu\mathrm{L}\,\mathrm{min}^{-1}$. Under these conditions, the bubble approach speed was approximately 0.5 mm/s, and the bubbles reached the prescribed size within approximately 3--4~s. A slow approach of the bubbles was used to minimize disturbances before coalescence. After contact, the intervening liquid film drained slowly, and coalescence occurred only after the film had thinned sufficiently to rupture. The bubbles remained for at least 10 min before coalescence. The bubble configuration was therefore considered approximately quasi-static immediately before film rupture. Due to the structure of the capillary, the bubble suspended above is actually connected to the air inside the capillary. During the coalescence process, the contact line at the capillary remains fixed.

The independent variables for the bubble coalescence process were the latitude of the relative contact position, $\theta_L$, and the gas-side contact angle at the wall, $\theta_C$. As shown in Fig.~\ref{fig:figure01}(b), the contact latitude $\theta_L$ was defined as the angle between the line joining the two bubble centroids and the horizontal wall. The contact latitude was set to $45^\circ$, $56^\circ$, $67^\circ$, $78^\circ$, and $90^\circ$, each with a standard deviation of $\pm2^\circ$. The contact angle of the wall $\theta_C$ was defined as the angle, measured through the gas phase, between the tangent to the bubble interface at the three-phase contact point and the solid wall. It should be noted that this gas-side definition differs in direction from the liquid-side definition often used in droplet studies. In this experiment, more than five independent experiments were conducted at each latitude and contact angle value.

The test surfaces were prepared by applying a uniform layer of hydrophobic coating solution (TUW-705) to the acrylic wall and drying it in an oven. The liquid-side advancing angle is 130 $\pm 3^\circ$, and the liquid-side receding angle is 53 $\pm 3^\circ$ for the coated surface after drying. The coating uniformity was assessed by spraying a fine water mist onto the surface and examining the resulting droplet number density, spatial distribution, and mean diameter. Because the bubble diameter was much larger than the diameters of the droplets produced by mist spraying, the coating was considered approximately uniform at the scale of the bubbles used in the experiments. The coated surfaces were subsequently immersed in water for different periods to obtain different wettability conditions. The measured gas-side contact angle increased with immersion time, as shown in Fig.~\ref{fig:figure01}(c). The error bars in Fig.~\ref{fig:figure01}c represent the standard deviation of the contact angle measurement.

The coalescence process was recorded using a high-speed camera (Phantom V1612) fitted with a macro lens (Laowa 100-mm F2.8). The exposure time was 7~$\mu\mathrm{s}$ and the spatial resolution was 0.02 mm/pixel. Images were acquired at 77,000 frames per second (fps) with a resolution of $512\times320$ pixels. A high-intensity fiber-optic lamp and a diffuser provided uniform backlighting and a sharp bubble silhouette.

For bridge-growth measurements, the bridge boundaries were identified using an edge-detection algorithm within a manually selected region of interest. Because the bridge formed the narrowest part of this region, its diameter was determined from the minimum distance between the opposing boundaries. This procedure was applied to successive frames to obtain the evolution of the bridge diameter.

For projected-area measurements, each image was binarized to distinguish the bubble region from the background. The pixels within the segmented bubble region were then counted and converted to physical area using the square of the spatial calibration factor. The strong intensity contrast between the bubble and the background facilitated segmentation and helped reduce pixel misclassification. Based on this method, the one-sided area could also be calculated. The dividing line connects the midpoint of the bubble--wall contact region to the midpoint of the bubble--capillary contact region. Pixels within the bubble region on either side of this line were counted to obtain the projected areas of the left and right portions. The standard deviation for measuring bridge radius and contact diameter is about 0.04 mm, and for projection area measurement is about $0.005\, \mathrm{mm}^2$.

\section{Results and discussion}\label{results-and-discussion}

\subsection{Stages of bubble coalescence}\label{stages-of-bubble-coalescence}

\begin{figure}[htbp]
\centering
\includegraphics[width=\linewidth]{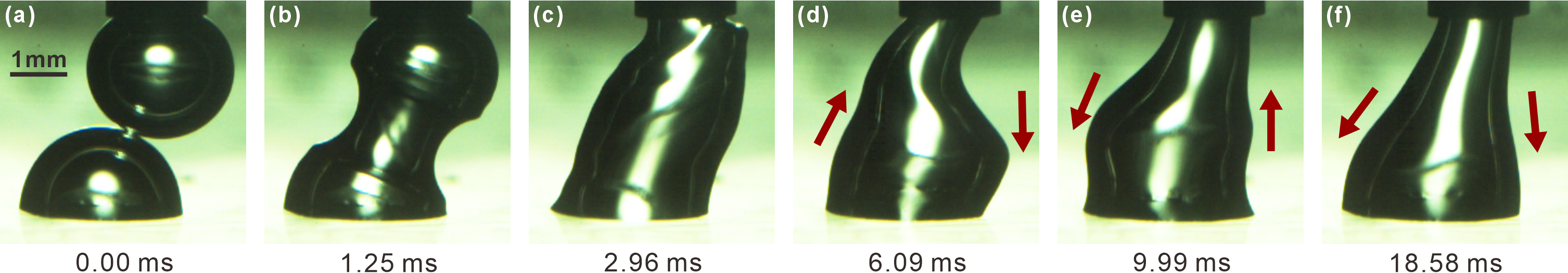}
\caption{High-speed images of a representative bubble-coalescence event: (a) initial contact; (b) bridge-growth stage; (c) large-amplitude oscillation and contact-line-displacement stage; and (d)--(f) stable damped-oscillation stage. Here, $\theta_L=67^\circ$.}\label{fig:figure02}
\end{figure}

A representative coalescence event is shown in Fig.~\ref{fig:figure02}. On the basis of the observed bubble-shape evolution and the dominant mechanisms, the coalescence of the wall-attached and capillary-held bubbles was divided chronologically into three stages: (I) bridge growth, (II) large-amplitude oscillation accompanied by contact-line displacement, and (III) stable damped oscillation. Each stage has distinct dynamic characteristics.

\begin{enumerate}
\def\labelenumi{(\Roman{enumi})}
\item
  \textbf{Bridge-growth stage.} When the two bubbles approach contact, a thin liquid film forms between them. Continued drainage reduces the film thickness until the film ruptures at a critical thickness \cite{Li1996,Yaminsky2010,Rice2006,Munro2015}, after which the gas bridge begins to grow. To ensure a consistent time origin, the first frame in which a bridge is identified is defined as $t=0$. The large interfacial curvature at the bridge neck produces a large Laplace-pressure difference, driving rapid bridge expansion and exciting capillary waves. The growth rate decreases as the bridge radius approaches the bubble radius. When the bridge radius becomes comparable to the bubble radius, capillary waves reach the wall, are reflected, and begin to interfere with subsequent bridge evolution, as illustrated by the frame at $2.96\ \mathrm{ms}$ in Fig.~\ref{fig:figure02}. The end of stage I is therefore defined as the instant at which the bridge radius equals the radius of the capillary-held bubble. The dynamics during this stage are dominated by the Laplace-pressure difference and liquid inertia. After the bridge growth, capillary waves will propagate along the bubble surface, causing bubble oscillation.
\item
  \textbf{Large-amplitude oscillation and contact-line-displacement stage.} After stage I, the newly merged bubble undergoes large-amplitude oscillations under the combined effects of surface tension and fluid inertia. Coalescence substantially reduces the total interfacial area, and part of the released surface energy is converted into kinetic energy of the interface and the surrounding liquid, producing pronounced deformation. After reaching the wall, the capillary waves generated by coalescence drive three-phase contact-line motion and increase the bubble--wall contact area. Reflected waves subsequently continue to participate in the bubble oscillation. During this process, some of the oscillatory energy is dissipated by viscous motion in the surrounding liquid, while contact-line motion and hysteresis provide an additional loss pathway. After several large-amplitude cycles, the contact line ceases to move appreciably and becomes pinned at an approximately fixed position. This instant defines the end of stage II. The duration of the contact-line-displacement stage is substantially longer than that of the bridge-growth stage.
\item
  \textbf{Stable damped-oscillation stage.} After bridge growth and the large-amplitude/contact-line-motion stage, the merged bubble enters a comparatively stable oscillatory regime. Residual kinetic energy sustains oscillation, but the bubble no longer undergoes abrupt global shape changes, and its amplitude gradually decays until a stable shape is reached. For two capillary-held bubbles, the post-rupture response can be analyzed using a classic damped-harmonic-oscillator model \cite{SaavedraMoreno2017}. For the present wall-attached/capillary-held pair, however, capillary-wave reflection at the wall perturbs the oscillation, and the projected-area amplitude can increase and decrease repeatedly instead of following a monotonic exponential envelope. This response is termed a composite oscillation here. As the contact latitude $\theta_L$ varies, the capillary waves on the two sides of the bubble exhibit different degrees of asymmetry and may even propagate in different directions at the same instant, as seen between 6.09 and 18.58 ms in Fig.~\ref{fig:figure02}. Stage III is therefore characterized by asymmetric interfacial motion on the two sides and the resulting nonmonotonic local amplitude of the projected-area signal. This stage lasts approximately 5--10 times as long as stage II and constitutes most of the observed post-coalescence dynamics.
\end{enumerate}

\subsection{Bridge-growth stage}\label{bridge-growth}

\begin{figure}[htbp]
\centering
\includegraphics[width=0.9\linewidth]{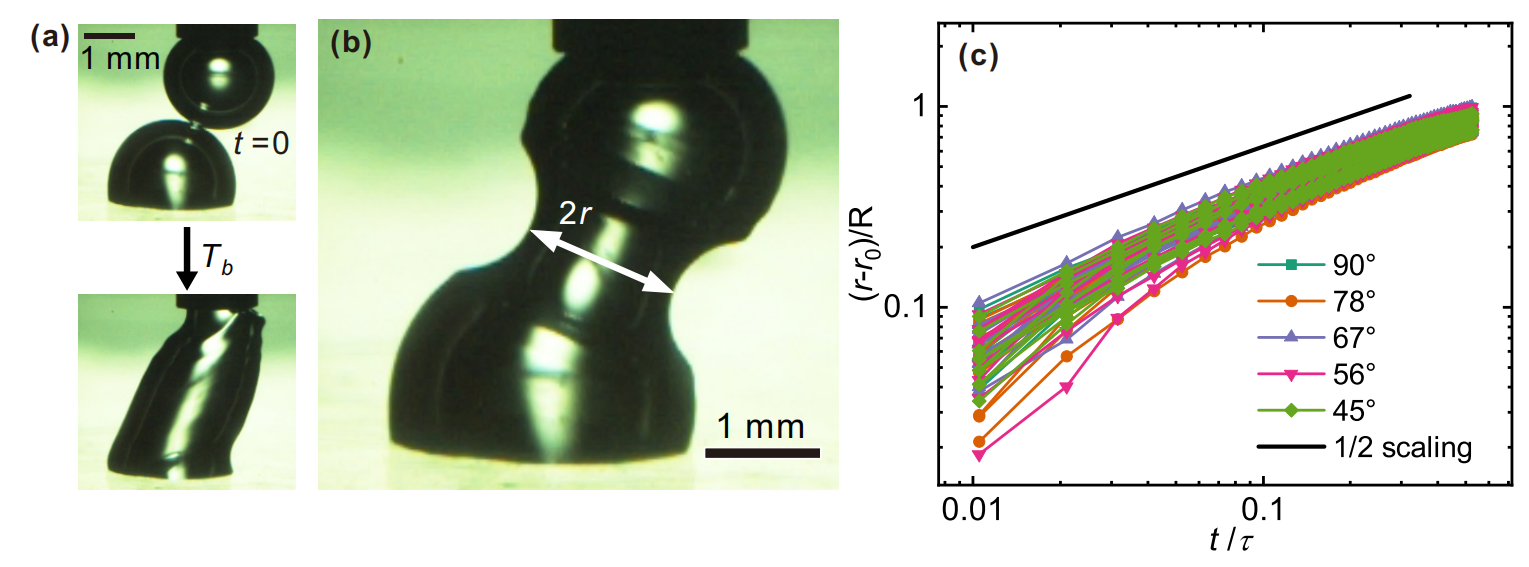}
\caption{Bridge growth during bubble coalescence: (a) definition of the bridge-growth time $T_b$; (b) definition of the bridge radius; and (c) bridge size as a function of time at different contact latitudes. The time intervals of data statistic and fitting are the same as the definition of the first stage: the frame where the air bridge begins to grow is defined as the start time, and the frame where the air bridge radius $r$ equals the bubble characteristic radius $R$ is defined as the end time.}\label{fig:figure03}
\end{figure}

The defining feature of the early stage is rapid growth of the gas bridge, as shown in Fig.~\ref{fig:figure03}. The bridge radius is defined as half the distance between the two interfacial saddle points flanking the bridge [Fig.~\ref{fig:figure03}(b)]. The first image in which a bridge can be identified is assigned $t=0$, and the instant at which the bridge radius reaches the initial radius of the capillary-held bubble marks the end of the bridge-growth stage. The interval between these two instants is defined as the bridge-growth time $T_b$, as shown in Fig.~\ref{fig:figure03}(a).

Previous studies have shown that, in a low-viscosity liquid, early bridge growth after film rupture is governed primarily by capillary pressure and liquid inertia. The large curvature at the bridge neck generates a large Laplace-pressure difference and accelerates the surrounding liquid. In the inertial--capillary regime, the characteristic bridge size approximately follows the 1/2-power law \cite{Paulsen2014}

\begin{equation}
\frac{r}{R} = C\left(\frac{t}{\tau}\right)^{1/2},
\end{equation}
where $r$ is the bridge radius, $R$ is the initial radius of the capillary-held bubble, $C$ is a proportionality coefficient, and $\tau$ is the inertial--capillary time scale given by
\begin{equation}
\tau = \left(\frac{\rho_l R^3}{\sigma}\right)^{1/2},
\end{equation}
where $\rho_l$ is the liquid density and $\sigma$ is the gas--liquid surface tension.

The relative importance of liquid viscosity can be characterized by the Ohnesorge number,
\begin{equation}
Oh = \frac{\mu_l}{\sqrt{\rho_l\sigma d}},
\end{equation}
where $\mu_l$ is the dynamic viscosity of the liquid and $d$=2$R$ is the selected characteristic length. For the bubbles of approximately $2\ \mathrm{mm}$ diameter used here, $Oh$ is of order $10^{-3}$, indicating that viscous effects are relatively weak.

To test whether bridge growth under the wall constraint still follows inertial--capillary scaling, the initial radius $R$ of the capillary-held bubble was used as the characteristic length, and time was normalized by $\tau$. Because the bridge already had a finite resolvable size in the first detected frame, subsequent growth was represented by the increment $r-r_0$, where $r_0$ is the bridge radius measured at $t=0$. The bridge radius growth time is about 2 ms. In the experiment, we used a high frame rate of 77,000 fps for full-process capture. At this frame rate, about 160 images were obtained, meaning 160 data points were involved in curve fitting. We believe the fitting error in this case is relatively small, meaning the impact of finite time resolution is small. Figure~\ref{fig:figure03}(c) shows $r-r_0$ as a function of time at the different contact latitudes.
For every contact latitude in Fig.~\ref{fig:figure03}(c), the bridge-growth data vary approximately linearly with $(t/\tau)^{1/2}$. Within the ranges of wall constraint and contact position examined here, bridge growth is therefore consistent with the $1/2$-power scaling. This consistency suggests that early bridge growth remains primarily inertial--capillary and that contact latitude has only a limited effect on the exponent over the resolved interval. To further confirm this, we perform exponential fitting for this power-law relationship. Power-law fitting yields an exponent of $n = 0.46 \pm 0.09$, where the uncertainty indicates the 95\% confidence interval. The fitting interval is restricted to the bridge-growth stage, beginning with the first detected bridge and ending when the bridge radius, $r$, reached the initial radius of the capillary-held bubble, $R$. The goodness of fit is $\mathrm{R}^2=0.995 \pm 0.003$, and the fitted prefactor $C$ ranges from 1 to 2 for different curves. These results are consistent with the inertial-capillary bridge-growth scaling discussed in Refs.~\cite{Munro2015,Paulsen2014}.

\subsection{Large-amplitude oscillation and contact-line-displacement stage}\label{large-amplitude-oscillation-and-contact-line-displacement}

Rapid bridge growth sets both phases in motion, while the reduction in total bubble surface area releases surface energy. Together, these effects produce intense deformation of the merged bubble. The capillary waves generated during bridge growth propagate along the interface toward both sides of the bubble. After reaching the wall region, they are reflected and interact with subsequent waves. Because the bubble is attached to the wall, the arriving waves also drive three-phase contact-line motion, changing the contact radius and bubble--wall attachment area. Contact-line motion redistributes the solid--gas, solid--liquid, and gas--liquid interfacial areas and may dissipate energy through contact-angle hysteresis and related mechanisms. Because the contact area between the bubble and the wall is large, when waves reach the wall, contact line dissipation and contact angle hysteresis will dissipate a significant portion of the energy. It therefore provides a plausible additional pathway for attenuation of the bubble oscillation.

\begin{figure}[htbp]
\centering
\includegraphics[width=0.70\linewidth]{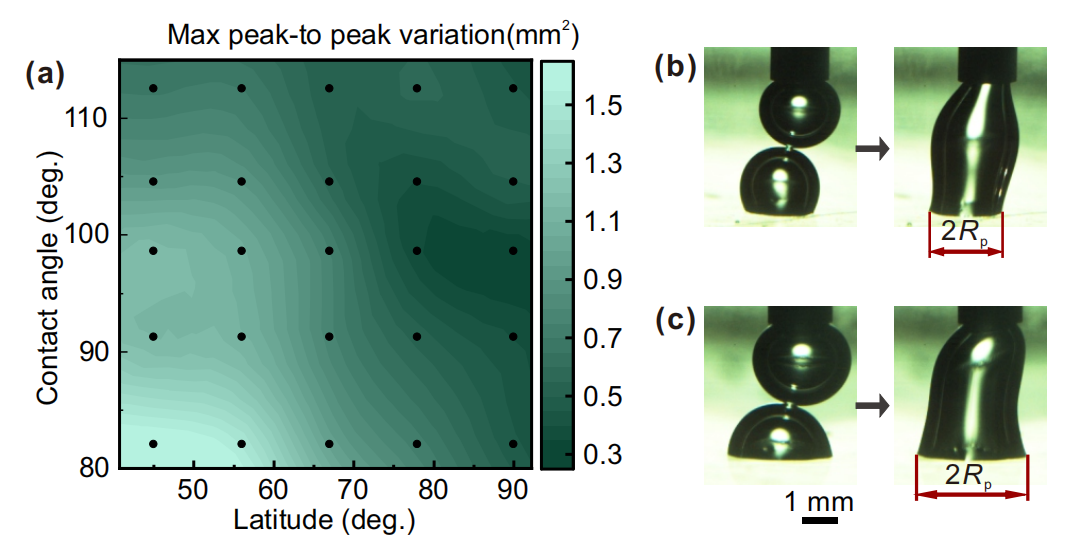}
\caption{(a) Maximum peak-to-peak variation in projected area during the large-amplitude stage as a function of contact latitude and gas-side contact angle; (b,c) bubble spreading on the wall at different gas-side contact angles: (b) $\theta_C=112^\circ$ and (c) $\theta_C=82^\circ$.}\label{fig:figure04}
\end{figure}

Figure~\ref{fig:figure04}(a) shows the maximum peak-to-peak variation in projected area, $A$, at different latitudes and contact angles. To better present the variation patterns of parameters with latitude and contact angle, we combine contour maps with data points to illustrate the experimental conditions and the corresponding results. The data points identify the measured conditions and represent the mean values obtained from repeated experiments. The interpolated contour maps provide a visual representation of the overall variation across the tested conditions. The contour maps were generated by linear interpolation with smoothing by TPS algorithm. Here, $A$ is the difference between the maximum and minimum projected areas within the same oscillation cycle:
\begin{equation}
A=A_{\mathrm{proj,max}}-A_{\mathrm{proj,min}}.
\end{equation}
This metric characterizes the deformation of the merged bubble during the large-amplitude stage. The maximum peak-to-peak variation generally decreases as latitude increases. Two factors may contribute. First, the relative bubble positions and the propagation of waves on the two sides become more symmetric at larger contact latitude, reducing asymmetric global deformation. Second, the maximum peak-to-peak variation usually occurs while the contact line is moving. As the contact latitude increases, the contact-line displacement driven by the wave that first reaches the wall becomes weaker, and the increase in attachment area becomes smaller; the associated large-scale deformation is therefore reduced. The maximum peak-to-peak variation also decreases as the gas-side contact angle increases. Under the contact-angle convention used here, an increase in gas-side contact angle corresponds to a more hydrophilic wall and less bubble spreading. Figures~\ref{fig:figure04}(b) and \ref{fig:figure04}(c) show that the contact radius $R_{\mathrm{p}}$ changes markedly with contact angle. A larger gas-side contact angle weakens bubble adhesion to the wall and reduces both contact-line displacement and the post-coalescence increase in attachment area, coinciding with a smaller maximum peak-to-peak variation in projected area.

\begin{figure}[htbp]
\centering
\includegraphics[width=0.9\linewidth]{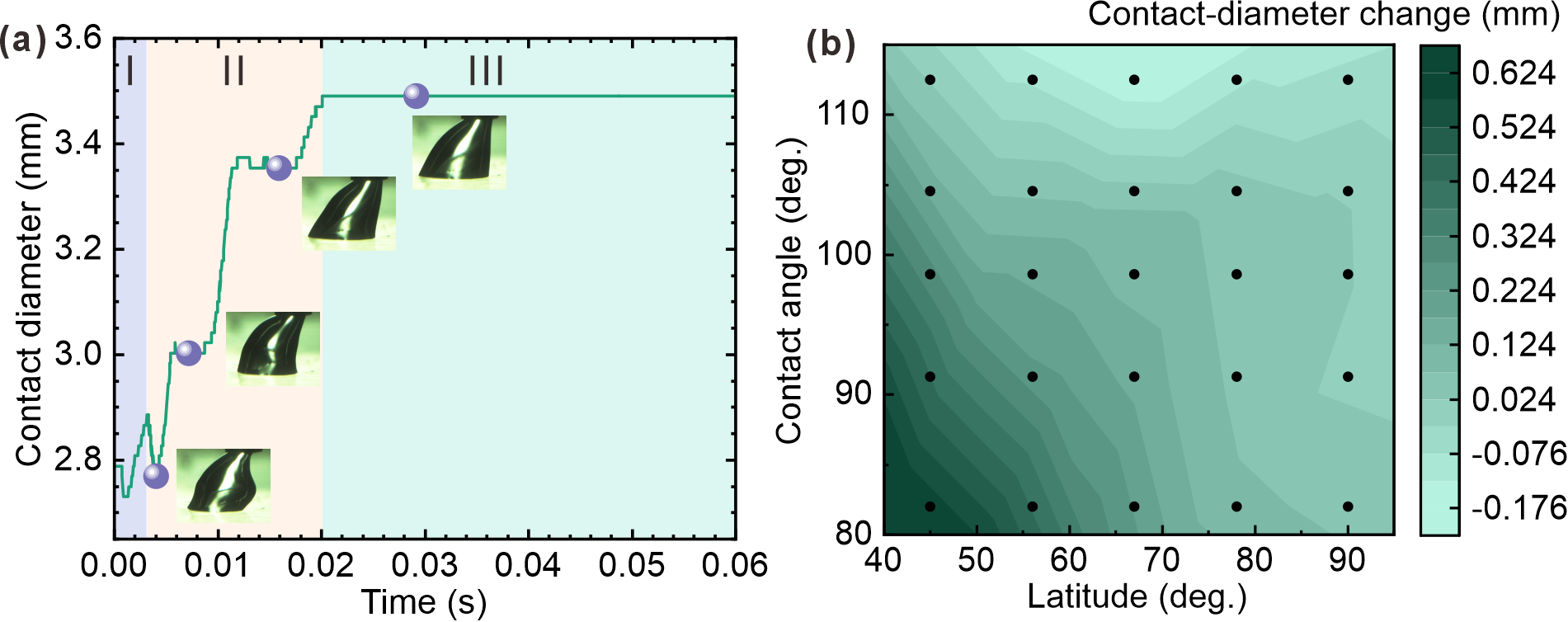}
\caption{(a) Contact diameter as a function of time during the large-amplitude stage for $\theta_L=45^\circ$ and $\theta_C=82^\circ$; (b) effects of contact latitude and gas-side contact angle on the net contact-diameter change $\Delta L$.}\label{fig:figure05}
\end{figure}

The bubble--wall contact diameter provides a direct measure of contact-line motion. Figure~\ref{fig:figure05}(a) shows its temporal evolution under a representative condition. During the large-amplitude stage, the contact diameter does not increase smoothly and monotonically; instead, it grows in a stepwise manner. After the bridge-growth stage, the capillary wave reaches the wall region and moves the contact line, initiating an increase in contact diameter. During the first step, the preexisting contraction of the left contact line gradually stops, while expansion on the right also pauses, producing a short plateau. The contact line is temporarily stationary during this interval. As the bubble subsequently oscillates to the left, the left interface rises, the left contact line changes from contraction to expansion, and the right contact line remains nearly fixed. A second short plateau occurs after the left contact line reaches its outermost position. The bubble then oscillates to the right, and further motion of the right contact line increases the contact diameter until appreciable motion ceases and the contact line stabilizes.

To quantify the effects of contact latitude and wall wettability on the contact-line motion, the net contact-diameter change is defined as
\begin{equation}
\Delta L=L_{{f}}-L_{{i}},
\end{equation}
where $L_{{i}}$ and $L_{{f}}$ are the contact diameters immediately before and after the contact-line-displacement interval, respectively. The contact diameter $L=2R_p$. Figure~\ref{fig:figure05}(b) shows $\Delta L$ for the different latitudes and contact angles. At $\theta_L=90^\circ$, the initial contact geometry is approximately left--right symmetric, and capillary-wave propagation on the two sides is similar. The contact diameter increases as the interface moves toward the wall and decreases as the interface recoils away from it. Expansion and contraction therefore offset each other to some extent, leaving a final $\Delta L$ close to zero. At $\theta_L<90^\circ$, coalescence is distinctly asymmetric. Once the bridge is fully developed, the wave on the wall-proximal side reaches the wall first and drives the corresponding contact line outward, increasing the contact diameter. The wave from the other side arrives later; meanwhile, surface tension drives the merged bubble toward a lower-surface-energy shape and the contact diameter partially retracts. The final $\Delta L$ is therefore the difference between the initial expansion and subsequent retraction. As latitude decreases, geometrical asymmetry increases and the first wave produces a larger outward displacement, while the subsequent retraction changes less markedly; $\Delta L$ therefore increases overall. Decreasing the gas-side contact angle corresponds to a more hydrophobic surface and stronger attachment of the bubble to the wall. This condition promotes outward contact-line motion and inhibits subsequent recoil, producing a larger net $\Delta L$.

\subsection{Stable damped-oscillation stage}\label{stable-damped-oscillation-of-the-coalesced-bubble}

After the contact-line-displacement stage, the three-phase contact line of the merged bubble is essentially pinned and its attachment position on the wall no longer changes appreciably. The interface nevertheless continues to oscillate under the combined effects of residual inertia and surface tension. Energy dissipation associated with contact-line motion is then greatly reduced, and oscillatory energy is attenuated mainly by viscous motion in the surrounding liquid. Surface tension provides the principal restoring force that drives the bubble toward its equilibrium shape, consistent with the restoring mechanism identified for translational oscillations of surface-associated millimeter-sized bubbles \cite{Lin2026}. As energy is dissipated, the deformation amplitude progressively decreases until the bubble stabilizes.

During this stage, the projected bubble area varies periodically with interfacial deformation. The temporal projected area was obtained by counting pixels within the segmented bubble region in each high-speed image. The bubble centroid was also extracted to characterize global translation and the oscillatory trajectory. A classical damped-harmonic-oscillator model was used as a reference for the basic decay:
\begin{equation}
S(t)=S_0\exp(-\beta t)\sin(\omega t+\varphi)+S_\mathrm{stable},
\end{equation}
where $S(t)$ and $S_{\mathrm{stable}}$ are the instantaneous and stabilized projected areas of the bubble, $S_0$ is the envelope amplitude coefficient at $t=0$, $\beta$ is the damping coefficient, $\omega$ is the angular frequency, and $\varphi$ is the initial phase. Comparison with this reference model indicates whether the projected-area signal follows a conventional exponentially damped oscillation.

\subsubsection{Mean period and oscillation duration}\label{mean-period-and-oscillation-duration}

\begin{figure}[htbp]
\centering
\includegraphics[width=0.85\linewidth]{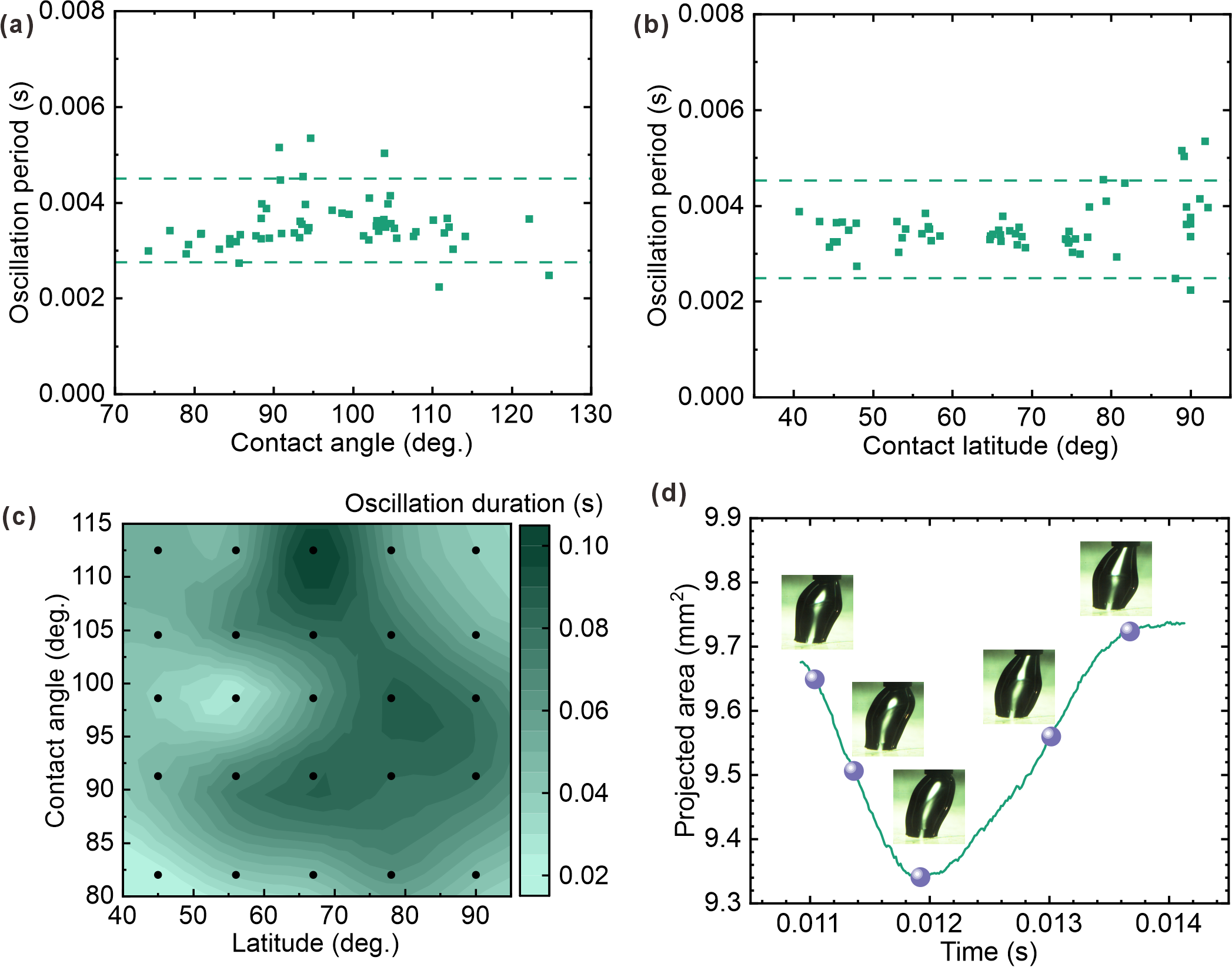}
\caption{(a) Mean oscillation period at different gas-side contact angles; (b) mean oscillation period at different contact latitudes; (c) effects of contact latitude and gas-side contact angle on oscillation duration; and (d) time variation of bubble shape and projected area during a representative oscillation cycle at $\theta_L=78^\circ$ and $\theta_C=112^\circ$. The dashed lines in (a) and (b) indicate the main range of the measured oscillation periods.}\label{fig:figure06}
\end{figure}

Figures~\ref{fig:figure06}(a) and \ref{fig:figure06}(b) show the mean period $t_{\mathrm{ave}}$ of the projected-area oscillation for different gas-side contact angles and contact latitudes, respectively. Over the tested range, the mean period lies mainly between 0.003 and 0.0045 s as the contact angle varies and between 0.0025 and 0.004 s as the contact latitude varies. Periodic changes in projected area are closely related to capillary-wave propagation along the interface. Figure~\ref{fig:figure06}(d) illustrates the correspondence between bubble shape and projected area during a representative cycle. As waves on the two sides propagate toward the middle of the bubble and broaden it laterally, the projected area increases to a peak. As the waves continue toward the constrained regions on the two sides and the global shape contracts, the projected area decreases to a trough. The projected-area period is therefore associated with the propagation time of interfacial waves. Both parent bubbles were maintained at approximately 2 mm in diameter, so the characteristic size of the merged bubble was similar among the test conditions. The wall contact angle and contact latitude changed the local shape and propagation paths, but their effects on the global path length were limited. Consequently, the mean period fluctuated within a relatively narrow range and showed no clear monotonic trend.

Figure~\ref{fig:figure06}(c) shows the projected-area oscillation duration $T_{\mathrm{osc}}$ at different latitudes and contact angles. The start of the stable oscillation stage is defined as the instant when appreciable contact-line motion ceases. The end is defined as the instant when the cycle amplitude falls below 10\% of its maximum value and remains below that threshold thereafter. If the amplitude exceeds the 10\% threshold more than 3 continuous periods, it will not be considered as the end of oscillation. The interval between these instants is defined as the oscillation duration $T_{\mathrm{osc}}$. This duration characterizes the persistence of the bubble oscillation and is used here as an overall indicator of attenuation.

The oscillation duration generally increases with gas-side contact angle. Under the present gas-side contact-angle definition, a larger gas-side angle corresponds to a more hydrophilic wall, a smaller spreading area, and weaker bubble attachment. The energy dissipation associated with contact-line motion and changes in attachment state is therefore inferred to decrease when the waves reach the wall, allowing the oscillation to persist longer.

As latitude increases, the oscillation duration first increases and then decreases, reaching a maximum near $67^\circ$--$78^\circ$. The overall attenuation is therefore slowest in this latitude range. Away from $90^\circ$, the capillary-wave paths on the two sides become asymmetric, and their propagation times and phases may differ. The longer duration near $67^\circ$--$78^\circ$ may consequently be related to asymmetric propagation and phase superposition, as examined further in Sec.~\ref{composite-oscillation}.

\subsubsection{Composite oscillation}\label{composite-oscillation}

\begin{figure}[htbp]
\centering
\includegraphics[width=0.85\linewidth]{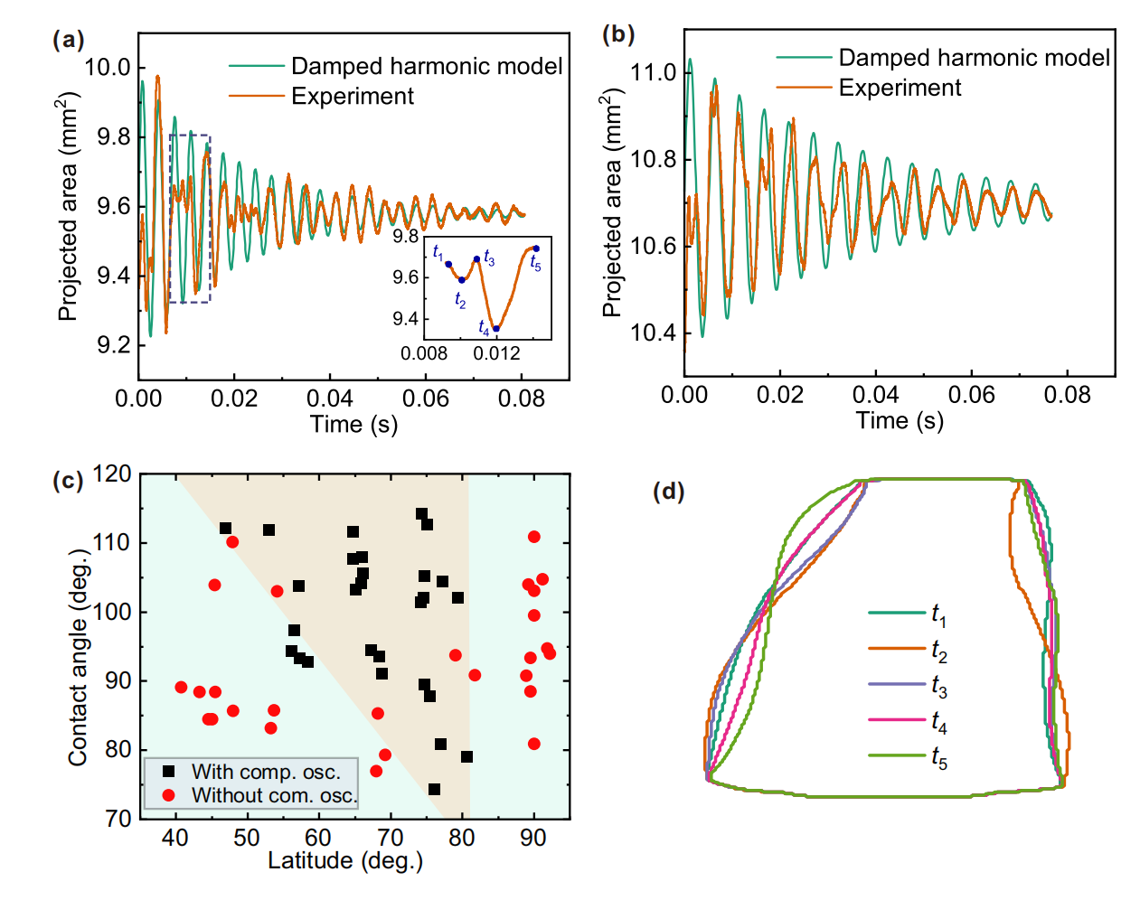}
\caption{(a) Comparison between the experimental curve and the classical damped-harmonic-oscillator model for a condition exhibiting composite oscillation, $\theta_L=78^\circ$ and $\theta_C=82.2^\circ$; (b) corresponding comparison for a condition without an identified composite oscillation, $\theta_L=90^\circ$ and $\theta_C=90.8^\circ$; (c) distribution of conditions with and without identified composite oscillations over contact latitude and gas-side contact angle; and (d) bubble contours from $t_1$ to $t_5$ in panel (a). The time from $t_1$ to $t_5$ are 9.34, 9.82, 10.7, 11.8, and 14.0 ms, respectively, with corresponding projected areas of 9.67, 9.59, 9.69, 9.36, and 9.75 $\mathrm{mm}^2$, respectively.}\label{fig:figure07}
\end{figure}

To examine why the oscillation duration varies among conditions, the measured projected-area signal $S(t)$ was compared with the damped-harmonic-oscillator model, as shown in Figs.~\ref{fig:figure07}(a) and \ref{fig:figure07}(b). Under the condition in Fig.~\ref{fig:figure07}(b), the measured curve remains relatively close to the fitted damped-harmonic-oscillator curve, and its amplitude decreases approximately monotonically with time. In Fig.~\ref{fig:figure07}(a), by contrast, the experimental signal deviates markedly from the fitted curve. Although the overall envelope continues to decay, the local amplitude first increases and then decreases over several consecutive cycles. This local amplitude re-growth superposed on an overall damped response is termed a composite oscillation. To distinguish it from ordinary cycle-to-cycle fluctuations, an event is classified as a composite oscillation when its local amplitude reaches at least 1.5 times the preceding local minimum amplitude over several cycles, which could last 3--5 periods. It should be noted that the occurrence of composite oscillations was always accompanied by a significant increase in amplitude over several cycles. This amplitude increase is regular and can be easily distinguished from random fluctuations caused by errors. Therefore, the 1.5 threshold essentially allows fluctuations within a certain range and has little impact on the judgment of composite oscillation. 

For two bubbles held by capillaries, the surface energy released during coalescence drives contraction, expansion, and decaying oscillation of the merged bubble \cite{SaavedraMoreno2017}. By contrast, the local amplitude re-growth observed under some of the present wall-constrained conditions suggests that the wall and the resulting asymmetric interfacial motion alter the post-coalescence response. Previous studies of coalescence between two capillary-held bubbles reported contraction, expansion, and damped oscillations of the merged bubble without identifying the composite oscillation described here\cite{Ata2011,Liu2024}. However, those experiments involved different conditions, including particles attached to the bubble surfaces, and cannot serve as matched controls for the present configuration. Although their results do not exclude contributions from capillary-induced contact-line pinning, wave reflection, or energy dissipation, their oscillation curves still satisfy the damped harmonic model. Therefore, the local amplitude re-growth observed under some of the present conditions may be associated with the asymmetric boundary conditions and interfacial motion in the wall--capillary configuration. Composite oscillation could be interpreted as an observed response of this combined configuration, mainly attributed to the wall. Note that for a bubble in an incompressible and inviscid liquid, its natural oscillation pattern is described by the following formula\cite{MorenoSoto2018}: $\Delta t=\tau n\Delta \theta/\sqrt{(n-1)(n+1)(n+2)}$. This expression is directly associated with the Rayleigh--Lamb frequency. When two sessile bubbles coalesce, their oscillation modes follow the above formula, and their oscillation period is proportional to the capillary time $\tau$. In the present study, when the bubble is in the bridge-growth stage, the oscillation mode can be calculated as $n = 20$ from the experimental images. Because the bridge-growth stage ends at $r = R$, the influence of viscosity in suppressing the higher-vibration modes is small in the later stage of wave transmission. During the oscillation stage after coalescence, Fig.~\ref{fig:figure05}(d) shows a good correspondence between the projected-area oscillation period and the surface-wave transmission, so the surface-wave transmission speed can be calculated through the projected-area oscillation period. By using this method, the bubble oscillation mode is obtained as $n\approx7$. This mode indicates that during the projected-area oscillation, the surface-wave transmission speed is dissipated by the viscous dissipation of the surrounding liquid and the contact-angle hysteresis at the wall; the bubble no longer undergoes intense expansion and contraction but instead exhibits high-frequency and local interfacial deformation. This is consistent with the projected-area oscillation behavior that we observed.

Figure~\ref{fig:figure07}(c) maps the conditions under which composite oscillations were identified at the different latitudes and gas-side contact angles. The response varies nonmonotonically with latitude and is concentrated near $67^\circ$--$78^\circ$. In that range, its occurrence coincides with the longer oscillation durations reported in Sec.~\ref{mean-period-and-oscillation-duration}, suggesting a possible association: local amplitude re-growth can keep the projected-area signal above the imposed threshold and thereby extend the measured duration.

At $\theta_L$ near $90^\circ$, the two parent bubbles are positioned more symmetrically and the interfacial propagation paths on the two sides are similar. To examine the relationship between asymmetric wave propagation and composite oscillation, contours from $t_1$ to $t_5$ were extracted over the first composite-oscillation interval in Fig.~\ref{fig:figure07}(a), as shown in Fig.~\ref{fig:figure07}(d). From $t_1$ to $t_3$, the crest position on the left changes little, whereas a local crest on the right moves appreciably, indicating that right-side deformation contributes more strongly to the change in total projected area during this interval. From $t_3$ to $t_5$, motion on the right weakens while the crest on the left moves more strongly, and the dominant contribution to the total area progressively switches to the left side. Thus, within one composite-oscillation interval, the dominant contribution to the projected-area variation alternates between the two sides. The contours suggest that the two sides do not move synchronously. When deformation strengthens on one side, deformation on the other may be weaker; as the two states interchange, their contributions to the global projected area alternate, producing local amplitude growth followed by decay.

Figure~\ref{fig:figure07}(c) indicates that composite oscillation is less frequent or weaker at lower latitudes and smaller gas-side contact angles. As discussed in Sec.~\ref{large-amplitude-oscillation-and-contact-line-displacement}, a smaller gas-side contact angle corresponds to stronger bubble attachment and to larger post-coalescence increases in contact diameter and attachment area. During contact-line expansion, part of the available interfacial/kinetic energy changes the attachment state and may be dissipated by contact-line hysteresis. Less oscillatory energy may therefore remain when stage III begins, making local amplitude re-growth difficult to resolve even if the two sides move somewhat asynchronously. At lower latitude, Fig.~\ref{fig:figure05}(b) shows a larger contact-diameter change and Fig.~\ref{fig:figure06}(c) shows a shorter oscillation duration. These observations are consistent with stronger initial contact-line motion and faster attenuation. A low-latitude configuration may thus be strongly asymmetric yet decay before the motions on its two sides combine to produce a clear composite-oscillation envelope.

The above observations suggest two possible requirements for composite oscillation. First, different propagation paths or interfacial motions on the two sides must generate a difference in period or phase. Second, sufficient oscillatory amplitude must remain after contact-line displacement for the two contributions to produce resolvable local re-growth in the global projected-area signal. At very high latitude, the coalescence geometry approaches symmetry and the period/phase difference may be small. At very low latitude, stronger contact-line motion and faster attenuation may suppress the subsequent response despite greater geometrical asymmetry. Within the tested range, conditions near $67^\circ$--$78^\circ$ may provide a favorable combination of interfacial asymmetry and residual oscillation strength.

\begin{figure}[htbp]
\centering
\includegraphics[width=1\linewidth]{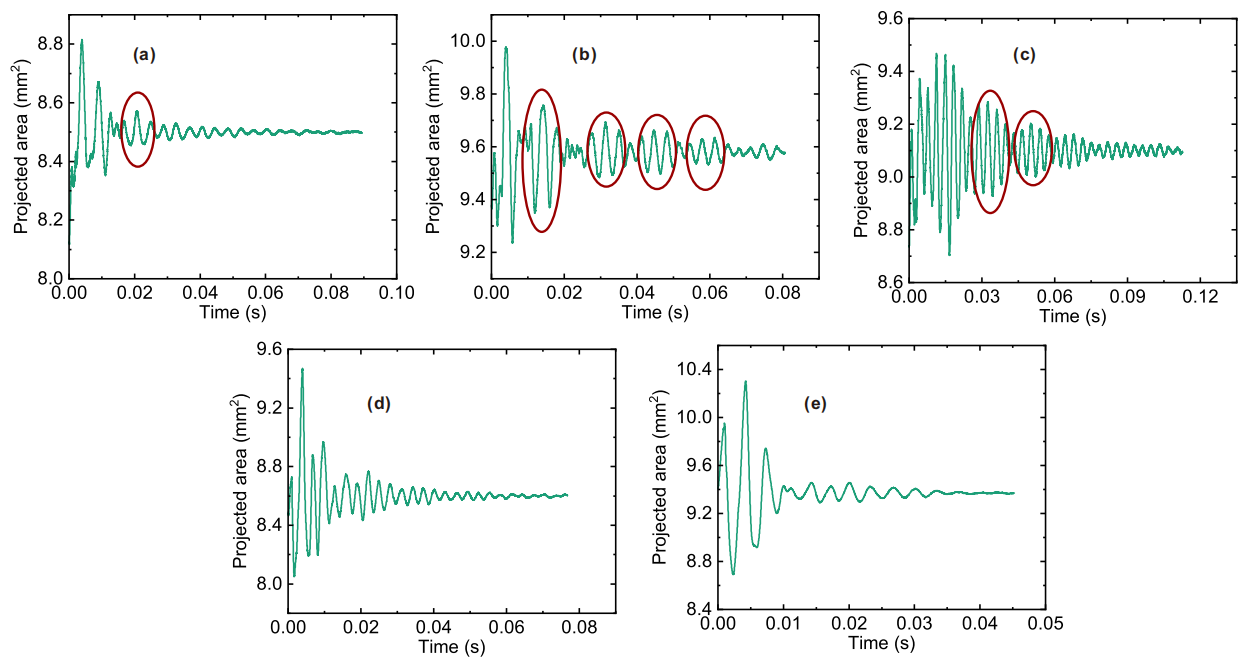}
\caption{Projected area of the merged bubble as a function of time at different contact latitudes $\theta_L$: (a) $90^\circ$, (b) $78^\circ$, (c) $67^\circ$, (d) $56^\circ$, and (e) $45^\circ$. The red ellipses highlight intervals containing composite oscillations.}\label{fig:figure08}
\end{figure}

Figures~\ref{fig:figure08}(a)--(e) show complete projected-area records from bridge formation to near cessation of oscillation at five latitudes and a gas-side contact angle of approximately $82^\circ$. Red circles indicate intervals classified as composite oscillation using the current criterion. Among the displayed examples, the event count and local amplitude are greatest at $78^\circ$; composite oscillation is weaker or less frequent at $67^\circ$ and $90^\circ$; and no event satisfying the current criterion is identified at $45^\circ$ or $56^\circ$. The displayed records therefore suggest a nonmonotonic latitude dependence, with the strongest composite oscillation near $67^\circ$--$78^\circ$. The first few cycles after bridge formation can also show increasing amplitude, but this early interval includes substantial contact-line displacement, changes in attachment area, and initial shape reconstruction. Initial amplitude growth during stage II is therefore excluded, and only re-growth after the contact line has become essentially fixed is considered.

\begin{figure}[htbp]
\centering
\includegraphics[width=0.9\linewidth]{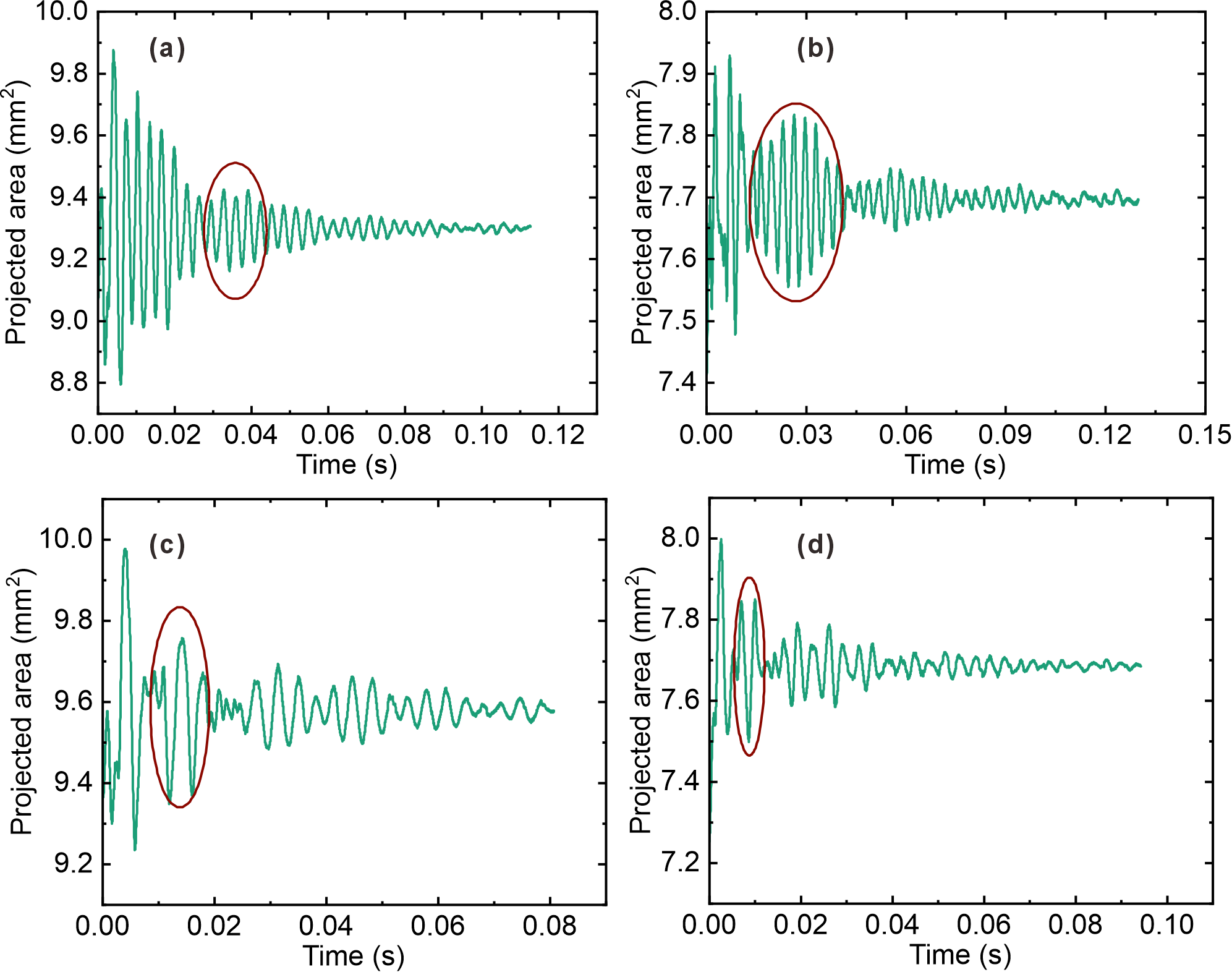}
\caption{Projected area of the merged bubble as a function of time under different wettability conditions: (a) $\theta_L=78^\circ$, $\theta_C=79^\circ$; (b) $\theta_L=78^\circ$, $\theta_C=112^\circ$; (c) $\theta_L=67^\circ$, $\theta_C=79^\circ$; and (d) $\theta_L=67^\circ$, $\theta_C=112^\circ$. The red circles highlight intervals containing composite oscillations.}\label{fig:figure09}
\end{figure}

Figures~\ref{fig:figure09}(a)--(d) compare complete projected-area records at different gas-side contact angles. At $\theta_L=78^\circ$, increasing the contact angle from approximately $79^\circ$ to $112^\circ$ leaves the local amplitude of each identified event near $0.4\ \mathrm{mm^2}$, but reduces the event count from approximately four to two. At $\theta_L=67^\circ$, increasing the contact angle reduces the maximum global peak-to-peak variation, while the identified event count increases from approximately one to two and the local event amplitude remains near $0.4\ \mathrm{mm^2}$. These results suggest that the effect of contact angle on composite oscillation depends on latitude. Changing contact angle simultaneously changes the attachment geometry, contact-line displacement, and post-coalescence bubble shape, which can alter both interfacial propagation paths and the attenuation rate. The same change in contact angle may therefore produce different responses at different latitudes.

\begin{figure}[htbp]
\centering
\includegraphics[width=0.95\linewidth]{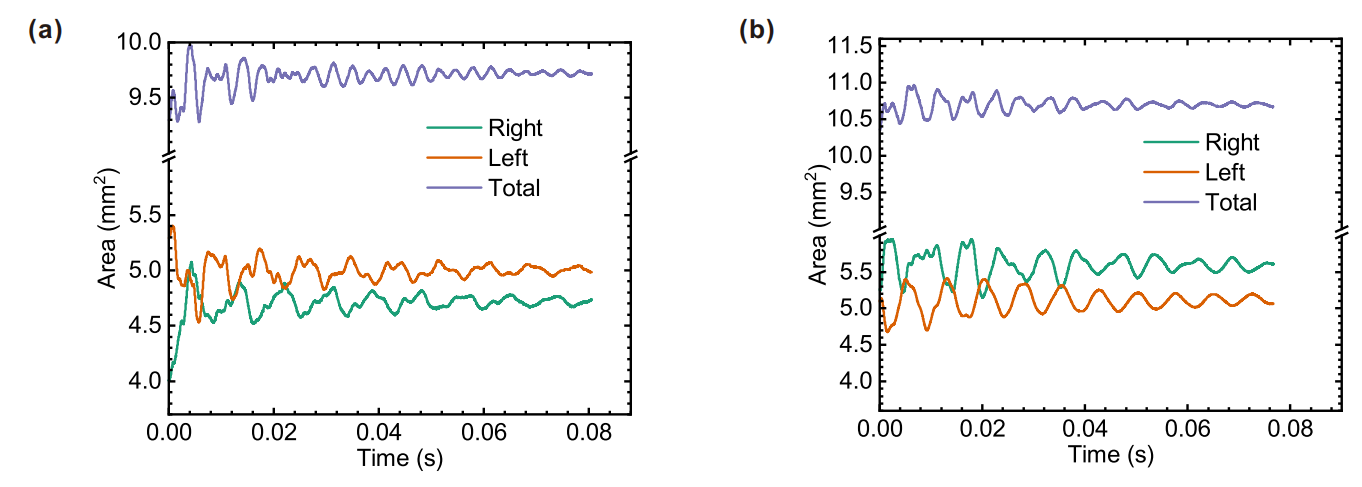}
\caption{Total, left-side, and right-side projected areas as functions of time for (a) a condition with an identified composite oscillation, $\theta_L=78^\circ$ and $\theta_C=82.2^\circ$, and (b) a condition without an identified composite oscillation, $\theta_L=90^\circ$ and $\theta_C=90.8^\circ$. To clearly present the three curves, we used the broken y-axis method, and there is no data in the broken region of the y-axis.}\label{fig:figure10}
\end{figure}

To examine the relationship between the two interfacial sides and composite oscillation, images acquired after contact-line displacement ceased were partitioned into two regions. The dividing line connects the midpoint of the bubble--wall contact region to the midpoint of the bubble--capillary contact region. Pixels within the bubble region on either side of this line were counted to obtain the projected areas of the left and right portions. Here, the relationship between the one-sided projected area and the total area satisfies the requirement $A_\text{total}=A_\text{left}+A_\text{right}$ at every point. Thus, the one-sided oscillation frequencies can be obtained, as shown in Figure~\ref{fig:figure10}. These one-sided frequencies are primary oscillation.
Figures~\ref{fig:figure10}(a) and \ref{fig:figure10}(b) compare the total, left-side, and right-side projected areas for cases with and without identified composite oscillations. In both displayed cases, the amplitudes of the two one-sided signals generally decay with time and appear more similar to conventional damped oscillations than does the total projected-area signal.

In Fig.~\ref{fig:figure10}(a), the characteristic period of either one-sided area is longer than the basic period of the total-area signal, and its frequency is reported to be approximately $1/4$--$1/3$ of the total-area frequency. This ratio can be obtained by separately calculating the one-side area oscillation period and the total area oscillation period. One modulation cycle from local amplitude growth to decay spans approximately 3--4 cycles of the total-area oscillation, a time scale comparable to the characteristic period of a one-sided signal. This correspondence is interpreted as possible modulation of the higher-frequency total-area oscillation by lower-frequency deformation on the two sides.

The left and right signals also exhibit a temporal offset. When one side approaches a local extremum, the other may still be increasing or decreasing. If one side reaches a maximum while the other is still increasing, the contributions reinforce one another and the local amplitude of the total projected area increases; if the other side is decreasing, the contributions partly cancel and the local amplitude decreases. The total local amplitude is usually small when both one-sided areas are close to their intermediate levels.
These observations are interpreted as evidence that a time offset between the two sides contributes to modulation of the total-area signal. The asymmetric wall constraint and contact orientation may give the two sides different geometries and propagation paths, thereby producing period and phase differences.
Figure~\ref{fig:figure10}(b) shows a case without identified composite oscillation. The left and right areas again decay, but their temporal offset is smaller. The total projected area undergoes continuous oscillations of unequal amplitude without a clear repeated growth--decay envelope.

\begin{figure}[htbp]
\centering
\includegraphics[width=0.85\linewidth]{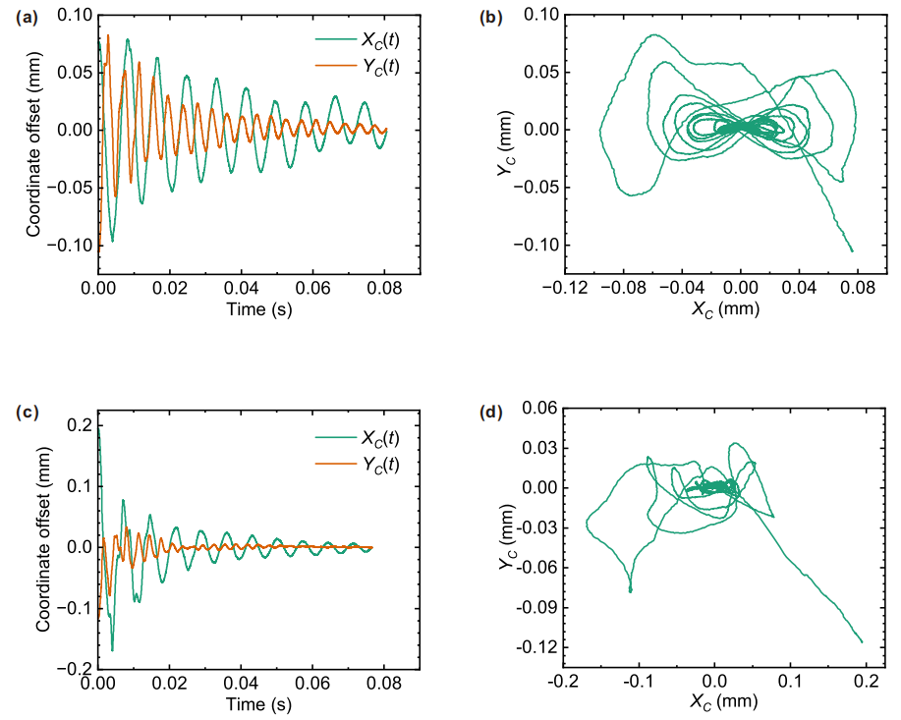}
\caption{Centroid motion of the merged bubble: (a) centroid coordinates $X_C$ and $Y_C$ and (b) two-dimensional trajectory for a condition with an identified composite oscillation; (c) centroid coordinates $X_C$ and $Y_C$ and (d) two-dimensional trajectory for a condition without an identified composite oscillation. The conditions are $\theta_L=78^\circ$, $\theta_C=82.2^\circ$ in (a,b) and $\theta_L=90^\circ$, $\theta_C=90.8^\circ$ in (c,d). The origin of the coordinate system is defined as the stabilized centroid of the bubble.}\label{fig:figure11}
\end{figure}

The wall constrains centroid motion normal to its surface more strongly than motion parallel to it, which may contribute to differences in the temporal behavior of the two coordinate components. Alternating deformation on the two sides during composite oscillation may also influence the coordination of centroid motion and the resulting trajectory. The global motion of the merged bubble was further assessed by tracking its centroid and comparing the temporal variations of the centroid coordinates with the two-dimensional trajectory.
Figure~\ref{fig:figure11}(a) shows the temporal variations of the centroid coordinates ($X_C$, $Y_C$) for a condition with an identified composite oscillation. The centroid of the stabilized merged bubble was taken as the reference position, where the $X$ direction is parallel to the wall and the $Y$ direction is normal to the wall. During approximately the first $0$--$0.05\ \mathrm{s}$, both $X_C$ and $Y_C$ vary periodically, with an evident phase difference between the two components. At later times, the amplitudes of both components generally decay. This behavior corresponds qualitatively to the local amplitude modulation of the projected-area signal.
Figure~\ref{fig:figure11}(b) shows the corresponding two-dimensional trajectory. The trajectory is irregular during bridge growth and contact-line displacement. During the stable-oscillation stage, the centroid moves around a comparatively fixed location and forms an 8-shaped trajectory. This trajectory indicates a relatively regular phase difference between centroid motion parallel to the wall ($X$) and normal to the wall ($Y$).

The wall limits motion normal to its surface more strongly than motion parallel to it, which may contribute to asynchronous centroid motion in the two directions. Alternating deformation on the two sides during composite oscillation may further affect the periodicity of the centroid path.
Figures~\ref{fig:figure11}(c) and \ref{fig:figure11}(d) show the centroid-coordinate variations and trajectory for a condition without an identified composite oscillation. Unlike Fig.~\ref{fig:figure11}(a), $X_C$ and $Y_C$ do not exhibit the same clear periodic coordination, and their oscillation amplitudes generally decay with time. At this point, the trajectory of $Y_C$ becomes more irregular. Although the period does not change much, still about 0.005 s, the amplitude does not show regular attenuation oscillations, but instead suddenly decreases after maintaining a certain amplitude for a certain period. The two-dimensional trajectory mainly consists of back-and-forth motion around a limited region, with appreciable displacement parallel to the wall but without the comparatively organized double-loop pattern observed in Fig.~\ref{fig:figure11}(b). This comparison indicates that the centroid motion under composite-oscillation conditions exhibits a more organized periodic trajectory.

\section{Conclusions}\label{conclusions}

High-speed imaging was used to investigate coalescence between a wall-attached bubble and a capillary-held bubble and to examine the effects of contact latitude and wall wettability. The coalescence process was divided into bridge growth, large-amplitude oscillation accompanied by contact-line displacement, and stable damped oscillation. Early bridge growth was consistent with inertial--capillary $1/2$-power scaling, and no clear change in the basic time exponent was resolved over the tested wall constraints and contact latitudes. Capillary waves generated by coalescence drove motion of the three-phase contact line. The net contact-diameter change generally increased as contact latitude and gas-side contact angle decreased, consistent with stronger effects of geometrical asymmetry and bubble attachment on contact-line motion. During the stable stage, the mean projected-area period showed no clear monotonic dependence on latitude or contact angle, whereas the threshold-defined oscillation duration was greatest near $67^\circ$--$78^\circ$. Under some conditions, the total projected area exhibited repeated local amplitude growth and decay superposed on an overall damped envelope. This composite oscillation was associated qualitatively with asymmetric and temporally offset motion on the two sides and appeared strongest near $67^\circ$--$78^\circ$ in the representative records. Conditions exhibiting composite oscillation also show a more pronounced 8-shaped centroid trajectory. Overall, the observations suggest that the wall has its greatest influence after the bridge has become fully developed, through contact-line motion and late-stage interfacial dynamics. It should be noted that this study only focused on the surface wave transmission and area oscillation patterns of bubbles under two-dimensional projection, whereas in three-dimension, strong asymmetry conditions can lead to significant out-of-plane oscillation. Therefore, the law of three-dimensional volume oscillation still requires further study. In addition, these findings apply to the tested millimetre-scale bubbles, fluid properties and boundary conditions. Although these findings cannot be directly extrapolated to boiling, water electrolysis and other practical systems, the asymmetric experimental conditions can provide mechanistic guidance for the asymmetric bubble-coalescence processes encountered in practice.

\section*{Acknowledgments}
This work is supported by the National Key Laboratory of Spacecraft Thermal Control (No. NKLST-JJ-202401012).

\section*{Author Declarations}
The authors have no conflicts to disclose.

\section*{Data Availability}
The data that support the findings of this study are available from the corresponding author upon reasonable request.

\bibliography{references}

\end{document}